\documentclass[11pt,a4paper]{article}
\usepackage[a4paper,margin=0.95in]{geometry}
\usepackage[T1]{fontenc}
\usepackage{lmodern}
\usepackage{graphicx} 
\usepackage{booktabs} 
\usepackage{multirow} 
\usepackage{array} 
\usepackage{float} 
\usepackage{subcaption} 
\usepackage{amsmath} 
\usepackage{amssymb} 
\usepackage{xcolor} 
\usepackage{listings} 
\usepackage{caption} 
\usepackage{hyperref} 
\usepackage{enumitem}
\usepackage{parskip}
\usepackage{titling}
\usepackage{xurl}
\usepackage{makecell}
\usepackage{biblatex}
\definecolor{reportred}{HTML}{0068B5}

\hypersetup{
colorlinks=true,
linkcolor=blue,
citecolor=blue,
urlcolor=blue
}

\title{\textbf{GFortran and \texttt{ifx} SIMD Performance \\on Intel Tiger Lake}}
\author{Suwesh Prasad Sah\\
\small \href{https://suwesh.github.io}{suwesh.github.io}}
\date{November 2026}

\begin{document}

\maketitle

\begin{abstract}
    Wider SIMD execution increases the arithmetic work represented by each instruction, but does not necessarily produce proportionally lower execution time. This paper compares GFortran and Intel \texttt{ifx} code generation for two single-threaded FP32 Fortran kernels on an Intel Tiger Lake processor: a dependency-sensitive inner product and an explicitly implemented native SGEMM. Scalar, AVX2, compiler-selected AVX-512, and explicitly requested 512-bit configurations were evaluated using repeated standalone timing, generated-assembly inspection, and Intel VTune Profiler measurements. For the inner product, GFortran widened the multiplication but performed horizontal reduction within each vector-loop iteration, yielding only a 1.05$\times$ AVX2 speedup and no material benefit from forced ZMM execution. In contrast, \texttt{ifx} generated independent partial accumulators and achieved a maximum speedup of 15.82$\times$. Native SGEMM exposed independent packed output updates and benefited more consistently from SIMD, reaching 4.38$\times$ with GFortran and 12.21$\times$ with \texttt{ifx}. IFX-AVX512-AUTO selected YMM arithmetic for both workloads despite targeting the AVX-512 architecture. Moreover, configurations with 100\% Vector Capacity Usage did not always produce the fewest clockticks or the lowest execution time. The results demonstrate that SIMD performance depends on the complete compiler-generated implementation, including accumulation structures, unrolling, register allocation, dynamic instruction count, and memory-hierarchy behavior, rather than nominal vector width alone.
\end{abstract}
\textbf{Keywords:} Fortran, SIMD, compiler optimization, AVX2, AVX-512, CPU microarchitecture, performance engineering
\\
\noindent\textbf{Artifacts and Supporting Evidence:} \href{https://github.com/suwesh/performance-engineering-series/tree/main/fortran-simd-tiger-lake}{Source code, benchmark measurements, Intel VTune Profiler results, binary disassembly, and scripts}
\\
\textbf{Notice:} This manuscript is a technical report and has not undergone peer review.
\\
\noindent\textcolor{reportred}{\rule{\textwidth}{0.7pt}}

\section{Introduction}
Many modern processors offer specialized hardware that allows a single instruction to perform multiple operations in parallel, such as Single Instruction, Multiple Data (SIMD) execution. These instructions primarily accelerate data-parallel workloads, including scientific calculations, physics simulations, and image and signal processing. Recent generations of Intel, AMD, and Arm processors provide vector instruction sets of different widths; Intel AVX-512~\cite{intel_avx512}, for example, can operate on vectors up to 64 bytes wide with a single instruction. 

The availability of wider vector instructions, however, does not guarantee a proportional increase in application performance. Intel AVX2 can operate on eight single-precision floating-point values in one 256-bit vector, while AVX-512 can operate on sixteen such values in one 512-bit vector~\cite{avx_intro, intel_avx512}. This suggests that AVX-512 may provide twice the arithmetic throughput of AVX2. In practice, realized performance also depends on the structure of the computation, data dependencies, register use, cache behavior, instruction scheduling, and the compiler's ability to generate efficient machine code. 

Fortran remains widely used in scientific and high-performance computing, where compilers are expected to transform ordinary numerical loops into efficient vector instructions. A programmer may express an operation using a straightforward scalar loop while relying on the compiler to identify vectorizable work, reassociate expressions, unroll loops, select an appropriate vector width, and schedule the resulting instructions. Different compilers may make different decisions even when given the same source code and targeting the same processor. Therefore, confirming that a loop was vectorized is not sufficient to determine whether the generated implementation uses the processor efficiently.

This work compares the SIMD performance of GFortran and Intel \texttt{ifx} on an Intel Core i5-1135G7 processor based on the Tiger Lake microarchitecture. Two FP32 kernels are evaluated: an inner-product kernel taken from the \texttt{fortran-nlp-kernels}~\cite{fortran_nlp_kernels} project and a native SGEMM kernel written for this study. The SGEMM kernel uses an explicit three-level Fortran loop rather than an external BLAS implementation, allowing compiler-generated SIMD to be examined directly. These kernels were selected because they expose different computational structures. The inner product contains a loop-carried reduction dependency, whereas SGEMM provides many independent updates, greater data reuse, and more opportunities for packed fused multiply-add operations. Both kernels are evaluated using single-threaded execution on one CPU core to isolate compiler-generated SIMD behavior from thread scheduling, synchronization, core affinity, and contention for shared processor resources.

Performance is evaluated using repeated execution-time measurements and Intel VTune Profiler. The analysis considers instructions retired, clockticks, cycles per instruction (CPI), Retiring, Core Bound, Memory Bound, and Vector Capacity Usage. These measurements distinguish between code that merely contains vector instructions and code that uses the wider execution pipeline efficiently.

This paper addresses the following research questions:

\begin{enumerate}
    \item How do GFortran and Intel \texttt{ifx} transform the same FP32 Fortran kernels under scalar, AVX2, and AVX-512 configurations, including compiler-selected and explicitly requested vector widths?

    \item How does the mathematical structure of a kernel, particularly reduction dependencies and independent accumulation paths, affect the performance benefit obtained from wider SIMD execution?

    \item Which microarchitectural characteristics explain cases where wider vectors or higher Vector Capacity Usage do not produce the lowest execution time?
\end{enumerate}

This work provides a controlled comparison of GFortran and Intel \texttt{ifx} across scalar, AVX2, and AVX-512 configurations using a reduction-heavy inner product and a native SGEMM kernel. Assembly inspection and VTune measurements relate the observed performance to accumulation strategy, vector width, CPI, cache-hierarchy behavior, and pipeline utilization. 

The remainder of this paper presents the background and methodology, followed by the results, discussion, threats to validity, future work, and conclusion.

\section{Background}
\subsection{SIMD Execution and CPU Microarchitecture}
Consider the element-wise addition of two FP32 vectors, $\mathbf{a}$ and $\mathbf{b}$. A scalar implementation computes one element per operation:
\begin{equation}
    c_i = a_i + b_i.
\end{equation}

The operation must be repeated for every element of the vectors. A packed SIMD instruction instead applies the same operation to several elements simultaneously:
\begin{equation}
    \mathbf{c}_{i:i+w-1} = \mathbf{a}_{i:i+w-1} + \mathbf{b}_{i:i+w-1},
\end{equation}
where $w$ is the number of data elements held in one vector register. On x86 processors supporting AVX-512, the architectural vector-register state is exposed through overlapping register views. An XMM register refers to the lower 128 bits, a YMM register refers to the lower 256 bits, and a ZMM register refers to the complete 512 bits of the corresponding vector register~\cite{intel_isa_extensions}:
\begin{equation}
    \underbrace{\mathrm{ZMM}_n}_{512\ \mathrm{bits}}
    \supset
    \underbrace{\mathrm{YMM}_n}_{256\ \mathrm{bits}}
    \supset
    \underbrace{\mathrm{XMM}_n}_{128\ \mathrm{bits}}
\end{equation}

AVX-512 provides 32 architectural vector registers, numbered from 0 to 31. The XMM, YMM, and ZMM names therefore represent overlapping width-specific views rather than separate register sets. AVX and AVX2 instructions can operate on the 256-bit YMM views, while AVX-512 instructions can operate on the full 512-bit ZMM registers or, with AVX-512VL, on the narrower XMM and YMM views. For FP32 data, these registers can hold four, eight, and sixteen packed values, respectively. Scalar FP32 instructions may also use only the lowest lane of an XMM register.

Many numerical kernels repeatedly evaluate an expression of the form 
\begin{equation}
    c \leftarrow c + ab.
\end{equation}

A fused multiply-add instruction performs the multiplication and addition as a single instruction with one final rounding step. For packed FP32 execution, a 256-bit FMA operates on eight lanes and represents 16 floating-point operations, while a 512-bit FMA operates on sixteen lanes and represents 32 floating-point operations. These are theoretical instruction-level capabilities; realized performance also depends on data availability, dependency structure, scheduling, and the number of independent operations available to the processor.

\subsection{Inner Product and Reduction Dependencies}
\label{section2-2}
For two FP32 vectors $\mathbf{x}$ and $\mathbf{y}$ of dimension $d$, their inner product is
\begin{equation}
    s = \mathbf{x} \cdot \mathbf{y} = \sum_{i=1}^{d} x_i y_i.
\end{equation}

For example, the inner product of two four-element vectors is 
\begin{equation}
    s = x_1y_1 + x_2y_2 + x_3y_3 + x_4y_4.
\end{equation}

A direct Fortran implementation uses one accumulator:
\begin{lstlisting}[language=Fortran]
similarity = 0.0_real32

do i = 1, dimension
    similarity = similarity + x(i) * y(i)
end do
\end{lstlisting}

This form creates a loop-carried dependency. Each update requires the result of the preceding update:
\begin{equation}
    s_i = s_{i-1} + x_i y_i.
\end{equation}

The resulting dependency chain can be represented as
\begin{equation}
    s_0 \rightarrow s_1 \rightarrow s_2 \rightarrow \cdots \rightarrow s_d.
\end{equation}

Although the individual products are independent, their accumulation into one variable is serially ordered. This can limit instruction-level parallelism because the processor cannot complete a later addition until the preceding accumulator value is available.

A compiler may shorten this dependency chain by partitioning the products among several partial sums. With four partial sums, for example,
\begin{align}
    s^{(0)} &= x_1y_1 + x_5y_5 + x_9y_9 + \cdots, \\
    s^{(1)} &= x_2y_2 + x_6y_6 + x_{10}y_{10} + \cdots, \\
    s^{(2)} &= x_3y_3 + x_7y_7 + x_{11}y_{11} + \cdots, \\
    s^{(3)} &= x_4y_4 + x_8y_8 + x_{12}y_{12} + \cdots.
\end{align}

The final result is then obtained through a shorter reduction:
\begin{equation}
    s = s^{(0)} + s^{(1)} + s^{(2)} + s^{(3)}.
\end{equation}

The partial sums form independent accumulation paths that can progress concurrently before being combined. This exposes more instruction-level parallelism than one persistent accumulator and can allow multiple arithmetic execution units to remain active.

This transformation preserves the inner-product operation over real numbers. However, FP32 addition is not perfectly associative because every intermediate result is rounded. Consequently,
\begin{equation}
    \operatorname{fl}
    \left(
        \operatorname{fl}(a+b)+c
    \right)
    \neq
    \operatorname{fl}
    \left(
        a+\operatorname{fl}(b+c)
    \right)
\end{equation}
for some inputs. Reassociated and vectorized reductions may therefore produce slightly different final bit patterns while remaining numerically equivalent within a defined tolerance.

\subsection{Matrix Multiplication}
\label{section2-3}
For matrices
\begin{equation}
    A \in \mathbb{R}^{M \times K},
    \qquad
    B \in \mathbb{R}^{K \times N},
\end{equation}

their product is
\begin{equation}
    C = AB,
    \qquad
    C \in \mathbb{R}^{M \times N}.
\end{equation}

Each element of the output matrix is the inner product of one row of $A$ and one column of $B$:
\begin{equation}
    C_{ij} = \sum_{k=1}^{K} A_{ik}B_{kj}.
\end{equation}

For two $2 \times 2$ matrices,
\begin{equation}
    A = \begin{bmatrix}
    a_{11} & a_{12} \\
    a_{21} & a_{22}
    \end{bmatrix},
    B = \begin{bmatrix}
    b_{11} & b_{12} \\
    b_{21} & b_{22}
    \end{bmatrix},
\end{equation}

the result is 
\begin{equation}
    C = \begin{bmatrix}
        a_{11}b_{11}+a_{12}b_{21} & a_{11}b_{12}+a_{12}b_{22} \\
        a_{21}b_{11}+a_{22}b_{21} & a_{21}b_{12}+a_{22}b_{22}
    \end{bmatrix}.
\end{equation}

The native SGEMM kernel evaluated in this work expresses this operation using an explicit three-level Fortran loop:
\begin{lstlisting}[language=Fortran]
C = 0.0_real32

do j = 1, n
    do k = 1, n
        do i = 1, n
            C(i,j) = C(i,j) + A(i,k) * B(k,j)
        end do
    end do
end do
\end{lstlisting}

For fixed values of $j$ and $k$, the scalar value $B(k,j)$ is reused while the inner loop updates multiple elements of $C(:,j)$:
\begin{equation}
    C(:,j) \leftarrow C(:,j) + A(:,k)B(k,j).
\end{equation}

Because Fortran stores multidimensional arrays in column-major order, successive values of $A(i,k)$ and $C(i,j)$ are contiguous as $i$ changes. The compiler can therefore load several elements of $A(:,k)$ and $C(:,j)$ into vector registers, broadcast the scalar $B(k,j)$ across its lanes, and apply packed fused multiply-add operations.

For square matrices of dimension $n$, matrix multiplication performs approximately 
\begin{equation}
    2n^3
\end{equation}
floating-point operations: one multiplication and one addition for each combination of $i$, $j$, and $k$. For the benchmark dimension $n=512$, one matrix multiplication performs
\begin{equation}
    2 \times 512^3 = 268{,}435{,}456
\end{equation}
floating-point operations.

Unlike a single inner product, SGEMM produces an entire matrix of output values and exposes many independent updates. It also reuses matrix elements across multiple calculations. This combination provides greater opportunity for loop unrolling, independent vector accumulators, packed fused multiply-add operations, and instruction-level parallelism. SGEMM therefore provides a contrasting workload for examining whether wider SIMD execution becomes more beneficial when the computation contains abundant independent arithmetic and data reuse.

\section{Experimental Methodology}
\subsection{System Under Test}
All experiments were conducted on an Intel Core i5-1135G7 processor based on the Tiger Lake microarchitecture. The processor contains four physical cores and eight logical processors and supports AVX2, FMA, and AVX-512. The system was operated through WSL2 using GNU Fortran 13.3.0, Intel \texttt{ifx} 2026.2.0, and Intel VTune Profiler 2026.7.0. Each benchmark was single-threaded and pinned to logical CPU 0 using \texttt{taskset -c 0} to prevent migration between logical processors during execution. Table~\ref{tab:system-configuration} summarizes the complete environment.

\begin{table}[H]
    \centering
    \begin{tabular}{ll}
    \toprule
    Component & Configuration \\
    \midrule
    Processor & Intel Core i5-1135G7 \\
    Microarchitecture & Tiger Lake \\
    Physical cores / logical processors & 4 / 8 \\
    L1 cache per core & 48 KiB data, 32 KiB instruction \\
    L2 cache per core & 1.25 MiB unified \\
    Shared L3 cache & 8 MiB \\
    Operating environment & WSL2, Linux kernel 6.6.87.2 \\
    GNU Fortran & 13.3.0 \\
    Intel \texttt{ifx} & 2026.2.0 \\
    Intel VTune Profiler & 2026.7.0 \\
    Execution affinity & Logical CPU 0 via \texttt{taskset -c 0} \\
    Execution scope & One software thread \\
    \bottomrule
    \end{tabular}
    \caption{System and software configuration.}
    \label{tab:system-configuration}
\end{table}

\subsection{Compiler Configurations}
The same FP32 source code was compiled using GNU Fortran 13.3.0 and Intel \texttt{ifx} 2026.2.0. Table~\ref{tab:compiler-configurations} summarizes the evaluated configurations. Compiler options specify the intended ISA target or vector-width preference, while the generated register width was verified separately through assembly inspection.

\begin{table}[H]
    \centering
    \begin{tabular}{llll}
    \toprule
    Identifier & Compiler & Configuration & Intended width \\
    \midrule
    GF-SCALAR & GFortran & \texttt{-O3 -fno-tree-vectorize} & Scalar \\
    GF-AVX2 & GFortran & \texttt{-O3 -mavx2 -mfma} & YMM \\
    GF-AVX512-ZMM & GFortran & \makecell[l]{\texttt{-O3 -march=tigerlake}\\ \texttt{-mprefer-vector-width=512}} & ZMM \\
    IFX-SCALAR & \texttt{ifx} & \texttt{-O3 -no-vec} & Scalar \\
    IFX-AVX2 & \texttt{ifx} & \texttt{-O3 -xCORE-AVX2} & YMM \\
    IFX-AVX512-AUTO & \texttt{ifx} & \texttt{-O3 -xCORE-AVX512} & Compiler-selected \\
    IFX-AVX512-ZMM & \texttt{ifx} & \makecell[l]{\texttt{-O3 -xCORE-AVX512}\\ \texttt{-mprefer-vector-width=512}} & ZMM \\
    \bottomrule
    \end{tabular}
    \caption{Compiler and SIMD configurations.}
    \label{tab:compiler-configurations}
\end{table}

The \texttt{IFX-AVX512-AUTO} configuration enables the AVX-512 architectural target while allowing \texttt{ifx} to select the vector width. The \texttt{GF-AVX512-ZMM} and \texttt{IFX-AVX512-ZMM} configurations explicitly request a preferred width of 512 bits. Plain AVX and \texttt{-march=native} configurations were excluded to keep the experiment focused on explicit and interpretable scalar, AVX2, and AVX-512 configurations.

\subsection{Experimental Workloads}
The evaluation uses two FP32 workloads whose mathematical structures and SIMD opportunities were described in Sections~\ref{section2-2} and ~\ref{section2-3}. Both workloads execute using one software thread and do not use OpenMP.

\subsubsection{Inner Product}
The inner-product workload uses the \texttt{inner\_product} subroutine from the \texttt{fortran-nlp-kernels} project. Two FP32 vectors of dimension $d=768$ are initialized deterministically and passed to the single-accumulator reduction loop described in Section~\ref{section2-2}.

The benchmark invokes the subroutine $100{,}000{,}000$ times and produces one scalar similarity value per invocation. Each input vector occupies 
\begin{equation}
    768 \times 4 = 3{,}072\ \text{bytes},
\end{equation}

giving a combined input size of $6{,}144$ bytes. The two vectors therefore fit within the 48 KiB L1 data cache of one processor core. Repeated invocations reuse the same input vectors, allowing the experiment to focus on reduction dependencies and compiler-generated arithmetic rather than streaming data from main memory.

\subsubsection{Native SGEMM}
The native SGEMM workload was written specifically for this study. It uses three $512 \times 512$ FP32 matrices and performs 500 repetitions of an explicit three-level \texttt{j-k-i} loop described in Section~\ref{section2-3}.

The implementation does not use an external BLAS library, matrix packing, cache blocking, or OpenMP. It therefore exposes the original Fortran loop directly to the compiler.

Each matrix occupies
\begin{equation}
    512^2 \times 4 = 1{,}048{,}576\ \text{bytes},
\end{equation}
or approximately 1 MiB. The three matrices have a combined nominal storage requirement of approximately 3 MiB. This exceeds the 1.25 MiB private L2 cache of one core but remains below the processor's 8 MiB shared L3 cache. The workload therefore provides an opportunity to examine both packed arithmetic and data movement through the cache hierarchy.

The matrices and vectors are initialized deterministically so that every compiler configuration receives identical FP32 inputs. Initialization occurs once before the repeated kernel execution and is included in the end-to-end execution time, but not repeated within the benchmark loop. Its cost is negligible relative to the repeated kernel workload.

\subsection{Correctness Validation}
All configurations received identical inputs through deterministic initialization. The inner-product scalar result and the SGEMM checksum, computed as the sum of all output-matrix elements, were computed against the corresponding \texttt{GF-SCALAR} result. Because reassociation and fused multiply-add operations may change FP32 rounding, bitwise equality was not required; relative differences below $10^{-3}$ were accepted.

\subsection{Execution-Time Measurement}
Execution time was measured separately from the profiler collection. Each binary was pinned to logical CPU 0 using \texttt{taskset -c 0}. Two unrecorded warm-up executions were followed by seven measured executions for every compiler and SIMD configuration. The system remained connected to external power, and no concurrent compute-intensive workloads were run during measurement.

Wall-clock, user, and system times were recorded using \texttt{/usr/bin/time}. The benchmark output was retained as a correctness check, while warm-up results were discarded. The final analysis reports the median, minimum, maximum, and coefficient of variation of the seven wall-clock measurements. The coefficient of variation is calculated as 
\begin{equation}
    \mathrm{CV} = \frac{\sigma}{\mu} \times 100\%,
\end{equation}
where $\sigma$ is the standard deviation and $\mu$ is the arithmetic mean. Execution times reported by VTune are not used as the primary timing measurements because profiler collection introduces additional overhead.

\subsection{Profiling and Generated-Code Analysis}
Each configuration was analyzed using Intel VTune Profiler Hotspots and Microarchitecture Exploration. One unrecorded warm-up execution preceded each profiler collection. Hotspots analysis identified the functions and instruction regions responsible for execution time, while Microarchitecture Exploration provided hardware-counter-based measurements of pipeline and execution behavior.

The analysis considers the following metrics:

\begin{itemize}
    \item \textbf{Instructions Retired:} architectural instructions that completed execution.
    \item \textbf{Clockticks:} processor clock events accumulated during execution.
    \item \textbf{Cycles per Instruction (CPI):} the ratio of clockticks to retired instructions.
    \item \textbf{Retiring:} pipeline slots associated with useful completed work.
    \item \textbf{Core Bound:} back-end stalls associated primarily with execution resources and dependency constraints.
    \item \textbf{Memory Bound:} back-end stalls associated with data delivery through the memory hierarchy.
    \item \textbf{Vector Capacity Usage:} VTune's estimates of the fraction of available floating-point vector capacity used by the workload.
\end{itemize}
Where supported by the collected hardware events, Memory Bound is further examined through its L1 Bound, L2 Bound, L3 Bound, and DRAM Bound components. 

Generated machine code was inspected to confirm scalar, YMM, and ZMM arithmetic; fused multiply-add generation; persistent and partial accumulation structures; and compiler-selected versus explicitly requested vector widths. Static occurrences of XMM, YMM, or ZMM registers are used as code-generation evidence and are not interpreted as dynamic instruction counts. Dynamic instruction measurements are obtained from VTune.

\section{Results}
\subsection{Numerical Correctness}
Table~\ref{tab:numerical-correctness} reports the observed outputs and differences relative to \texttt{GF-SCALAR}. All configurations satisfied the numerical acceptance criterion.

\begin{table}[H]
    \centering
    \small
    \setlength{\tabcolsep}{3.5pt}
    \begin{tabular}{lrrr|rrr}
    \toprule
    & \multicolumn{3}{c|}{Inner product}
    & \multicolumn{3}{c}{Native SGEMM} \\
    \cmidrule(lr){2-4}
    \cmidrule(lr){5-7}
    Configuration & Output & Abs. diff. & Rel. diff. & Checksum & Abs. diff. & Rel. diff. \\
    \midrule
    GF-SCALAR & 188.019897 & 0 & 0 & 32,911,558 & 0 & 0 \\
    GF-AVX2 & 188.019897 & 0 & 0 & 32,911,558 & 0 & 0 \\
    GF-AVX512-ZMM & 188.019897 & 0 & 0 & 32,911,558 & 0 & 0 \\
    IFX-SCALAR & 188.019900 & $3.00{\times}10^{-6}$ & $1.60{\times}10^{-8}$ & 32,911,558 & 0 & 0 \\
    IFX-AVX2 & 188.020000 & $1.03{\times}10^{-4}$ & $5.48{\times}10^{-7}$ & 32,900,122 & 11,436 & $3.47{\times}10^{-4}$ \\
    IFX-AVX512-AUTO & 188.020000 & $1.03{\times}10^{-4}$ & $5.48{\times}10^{-7}$ & 32,900,122 & 11,436 & $3.47{\times}10^{-4}$ \\
    IFX-AVX512-ZMM & 188.020000 & $1.03{\times}10^{-4}$ & $5.48{\times}10^{-7}$ & 32,900,122 & 11,436 & $3.47{\times}10^{-4}$ \\
    \bottomrule
    \end{tabular}
    \caption{Numerical agreement across compiler and SIMD configurations. All reported outputs were finite. The maximum relative differences were $5.48\times10^{-7}$ for the inner product and $3.47\times10^{-4}$ for the SGEMM checksum.}
    \label{tab:numerical-correctness}
\end{table}

\subsection{Inner-Product Results}
\subsubsection{Execution Time and Speedup}
Table~\ref{tab:ip-timing} summarizes the standalone inner-product timing measurements. Speedup is calculated relative to the scalar configuration of the same compiler.

\begin{table}[H]
    \centering
    \begin{tabular}{lrrrrr}
    \toprule
    Configuration & Median (s) & Minimum (s) & Maximum (s) & CV (\%) & Speedup \\
    \midrule
    GF-SCALAR & 78.52 & 77.03 & 80.19 & 1.48 & 1.00$\times$ \\
    GF-AVX2 & 75.07 & 74.33 & 77.11 & 1.26 & 1.05$\times$ \\
    GF-AVX512-ZMM & 78.17 & 76.58 & 82.89 & 2.87 & 1.00$\times$ \\
    \midrule
    IFX-SCALAR & 52.37 & 50.96 & 60.19 & 7.17 & 1.00$\times$ \\
    IFX-AVX2 & 3.99 & 3.94 & 5.72 & 14.79 & 13.13$\times$ \\
    IFX-AVX512-AUTO & 4.25 & 3.97 & 5.70 & 13.68 & 12.32$\times$ \\
    IFX-AVX512-ZMM & 3.31 & 3.10 & 3.77 & 6.64 & 15.82$\times$ \\
    \bottomrule
    \end{tabular}
    \caption{Inner-product execution time and within-compiler speedup.}
    \label{tab:ip-timing}
\end{table}

GFortran obtained only a small improvement from AVX2, reducing the median execution time from 78.52~s to 75.07~s, corresponding to a speedup of 1.05$\times$. The forced-ZMM configuration recorded a median of 78.17~s and therefore provided no material advantage over the scalar baseline.

The \texttt{ifx} configurations produced substantially different results. The scalar configuration completed in a median of 52.37~s, while AVX2 reduced the median to 3.99~s. The automatically selected AVX-512 configuration recorded 4.25~s, whereas explicitly requesting 512-bit width reduced the median to 3.31~s. The forced-ZMM configuration was consequently the fastest inner-product implementation, achieving a 15.82$\times$ speedup over IFX-SCALAR.

Notably, IFX-SCALAR outperformed both GF-AVX2 and GF-AVX512-ZMM.

\subsubsection{Generated Reduction Structures}
Hotspots analysis identified \texttt{inner\_product} as the dominant function in every configuration. Table~\ref{tab:ip-generated-structures} summarizes the arithmetic width, sampled instruction hotspots, accumulator organization, and final reduction generated by each compiler. 

The scalar GFortran implementation accumulated every product into \texttt{xmm1}. Each \texttt{addss} therefore depended on the value produced by the preceding loop iteration. GFortran's AVX2 and forced-ZMM implementations widened the multiplication to YMM and ZMM registers, respectively, but reduced the resulting lanes into the same scalar accumulator during every vector-loop iteration. Their hot loops contained repeated shuffle, extraction, and scalar-add instructions. 

The scalar \texttt{ifx} implementation instead unrolled the loop and used \texttt{xmm0}--\texttt{xmm3} to construct several partial sums before combining them through a shorter scalar reduction tree. The vectorized \texttt{ifx} implementations extended this structure to four independent vector accumulators. IFX-AVX2 and IFX-AVX512-AUTO both used YMM-width \texttt{vfmadd231ps} instructions, while IFX-AVX512-ZMM used four ZMM-width accumulators. After the main loop, each implementation first combined the vector accumulators pairwise and then performed a horizontal reduction to one scalar result.

\begin{table}[H] 
    \centering 
    \small 
    \setlength{\tabcolsep}{4pt} 
    \begin{tabular}{@{} l l l r p{3cm} p{4cm} @{}} 
    \toprule 
    Configuration & Width & \makecell[l]{Hottest\\instruction} & Share & Accumulation structure & Final reduction \\ 
    \midrule 
    GF-SCALAR       & \makecell[l]{XMM\\scalar} & \texttt{cmp} & 74.3\% & \makecell[l]{One scalar\\accumulator} & \makecell[l]{None} \\ 
    GF-AVX2         & YMM        & \texttt{cmp} & 12.9\% & \makecell[l]{One scalar\\accumulator} & \makecell[l]{Per-iteration lane\\extraction} \\ 
    GF-AVX512-ZMM   & ZMM        & \texttt{vaddss}/\texttt{cmp} & 6.4\% & \makecell[l]{One scalar\\accumulator} & \makecell[l]{Per-iteration lane\\extraction} \\ 
    IFX-SCALAR      & \makecell[l]{XMM\\scalar} & \texttt{addss} & 19.7\% & \makecell[l]{Unrolled\\partial-sum tree} & \makecell[l]{Scalar tree\\reduction} \\ 
    IFX-AVX2        & YMM        & \texttt{vfmadd231ps} & 38.0\% & \makecell[l]{Four YMM\\accumulators} & \makecell[l]{Pairwise and\\horizontal reduction} \\ 
    IFX-AVX512-AUTO & YMM        & \texttt{vfmadd231ps} & 30.3\% & \makecell[l]{Four YMM\\accumulators} & \makecell[l]{Pairwise and\\horizontal reduction} \\ 
    IFX-AVX512-ZMM  & ZMM        & \texttt{vfmadd231ps} & 15.2\% & \makecell[l]{Four ZMM\\accumulators} & \makecell[l]{Pairwise and\\horizontal reduction} \\ 
    \bottomrule 
    \end{tabular} 
    \caption{Generated reduction structures for the inner-product kernel. Instruction percentages represent VTune hotspot sample attribution.} 
    \label{tab:ip-generated-structures} 
\end{table}

\subsubsection{Microarchitectural Measurements}
Table~\ref{tab:ip-microarchitecture} summarizes the principal Microarchitecture Exploration metrics for the inner-product workload. Clockticks and retired instructions are reported in billions. 

\begin{table}[H] 
    \centering 
    \small 
    \setlength{\tabcolsep}{3.5pt} 
    \resizebox{\textwidth}{!}{ 
        \begin{tabular}{lrrrrrrr} 
        \toprule Configuration & Instructions (B) & Clockticks (B) & CPI & Retiring (\%) & \makecell[l]{Core\\Bound (\%)} & \makecell[l]{Memory\\Bound (\%)} & \makecell[l]{Vector\\Capacity (\%)} \\ 
        \midrule 
        GF-SCALAR & 451.226 & 294.814 & 0.653 & 27.0 & 54.9 & 16.9 & 6.2 \\ 
        GF-AVX2 & 176.004 & 193.080 & 1.097 & 20.4 & 68.9 & 27.3 & 11.1 \\ 
        GF-AVX512-ZMM & 164.638 & 198.943 & 1.208 & 19.8 & 75.2 & 20.3 & 11.8 \\ 
        IFX-SCALAR & 141.365 & 133.663 & 0.946 & 22.8 & 58.0 & 15.8 & 6.2 \\ 
        IFX-AVX2 & 9.382 & 9.295 & 0.991 & 20.7 & 26.4 & 7.2 & 49.0 \\ 
        IFX-AVX512-AUTO & 9.091 & 9.002 & 0.990 & 21.7 & 24.6 & 7.4 & 48.9 \\ 
        IFX-AVX512-ZMM & 7.222 & 7.186 & 0.995 & 20.8 & 31.9 & 15.2 & 96.3 \\ 
        \bottomrule 
    \end{tabular} } 
    \caption{Microarchitectural measurements for the inner-product workload.} 
    \label{tab:ip-microarchitecture} 
\end{table} 

The GFortran vectorized configurations retired fewer instructions than GF-SCALAR, but this reduction did not translate into a corresponding decrease in clockticks. GF-AVX2 and GF-AVX512-ZMM recorded higher CPI and Core Bound values than the scalar configuration. Their reported Vector Capacity Usage also remained close to 11\%, despite the use of YMM and ZMM instructions. 

The ifx vectorized configurations produced a much larger reduction in both retired instructions and clockticks. IFX-AVX512-ZMM retired 7.222 billion instructions and accumulated 7.186 billion clockticks, compared with 141.365 billion instructions and 133.663 billion clockticks for IFX-SCALAR. It also reached 96.3\% Vector Capacity Usage. IFX-AVX2 and IFX-AVX512-AUTO produced nearly identical CPI and vector-capacity values, consistent with both configurations using YMM-width arithmetic.

Table~\ref{tab:ip-instruction-regions} reports the aggregated clockticks, retired instructions, and CPI for the dominant loop region of each configuration.

The instruction-region measurements show that GFortran's vectorized implementations substantially reduced the number of retired instructions, but did not produce a proportional reduction in clockticks. GF-AVX2 retired 174.634 billion instructions within the dominant loop region, compared with 449.878 billion for GF-SCALAR, while its region CPI increased from 0.652 to 1.091. GF-AVX512-ZMM reduced the instruction count further to 163.392 billion, but accumulated more clockticks than GF-AVX2 and recorded the highest region CPI at 1.202.

The ifx vectorized loops produced much larger reductions in both instructions and clockticks. IFX-AVX2 and IFX-AVX512-AUTO used four independent YMM FMA accumulators and recorded similar region-level measurements. IFX-AVX512-ZMM widened the same structure to four ZMM accumulators, reducing the dominant loop region to 4.145 billion clockticks and 3.876 billion retired instructions. The horizontal reduction was performed after the main accumulation loop rather than for every input vector.

\begin{table}[H]
    \centering
    \small
    \setlength{\tabcolsep}{3.5pt}
    \resizebox{\textwidth}{!}{
    \begin{tabular}{llrrrl}
    \toprule
    Configuration & \makecell[l]{Dominant instruction\\region} & \makecell[l]{Clockticks\\(B)} & \makecell[l]{Instructions\\(B)} & \makecell[l]{Region\\CPI} & Principal observation \\
    \midrule
    GF-SCALAR & Scalar multiply-add loop & 293.194 & 449.878 & 0.652 & \makecell[l]{Persistent scalar\\accumulator} \\
    GF-AVX2 & \makecell[l]{YMM multiply and\\in-loop horizontal reduction} & 190.529 & 174.634 & 1.091 & \makecell[l]{Shuffle, extraction, and\\scalar accumulation} \\
    GF-AVX512-ZMM & \makecell[l]{ZMM multiply and\\in-loop horizontal reduction} & 196.442 & 163.392 & 1.202 & \makecell[l]{Extensive extraction and\\scalar accumulation} \\
    IFX-SCALAR & \makecell[l]{Unrolled scalar\\partial-sum loop} & 132.552 & 140.270 & 0.945 & \makecell[l]{Several partial paths\\combined inside the loop} \\
    IFX-AVX2 & \makecell[l]{Four-accumulator\\YMM FMA loop} & 6.773 & 6.970 & 0.972 & \makecell[l]{Independent packed\\FMA accumulation} \\
    IFX-AVX512-AUTO & \makecell[l]{Four-accumulator\\YMM FMA loop} & 6.629 & 6.684 & 0.992 & \makecell[l]{YMM execution under\\the AVX-512 target} \\
    IFX-AVX512-ZMM & \makecell[l]{Four-accumulator\\ZMM FMA loop} & 4.145 & 3.876 & 1.069 & \makecell[l]{Full-width packed FMA\\accumulation} \\
    \bottomrule
    \end{tabular}}
    \caption{Instruction-level measurements for the selected dominant inner-product loop regions. Clockticks and retired instructions were summed across the instructions included in each identified loop region.}
    \label{tab:ip-instruction-regions}
\end{table}

The configuration-level measurements are consistent with the generated reduction structures reported in Table~\ref{tab:ip-generated-structures}. The GFortran vectorized configurations reduced retired instructions but recorded higher CPI and Core Bound than GF-SCALAR, whereas the vectorized \texttt{ifx} configurations reduced both retired instructions and clockticks substantially. The causes of these differences are examined in Section~\ref{sec-5}.

\subsection{Native SGEMM Results}
\subsubsection{Execution Time and Speedup}
Table~\ref{tab:sgemm-timing} presents the standalone timing results for the native SGEMM workload. Speedup is calculated relative to the scalar configuration produced by the same compiler.

\begin{table}[H]
    \centering
    \begin{tabular}{lrrrrr}
    \toprule
    Configuration & Median (s) & Minimum (s) & Maximum (s) & CV (\%) & Speedup \\
    \midrule
    GF-SCALAR & 24.87 & 23.22 & 25.32 & 3.62 & 1.00$\times$ \\
    GF-AVX2 & 5.68 & 5.33 & 7.73 & 14.02 & 4.38$\times$ \\
    GF-AVX512-ZMM & 5.79 & 5.43 & 7.16 & 12.26 & 4.30$\times$ \\
    \midrule
    IFX-SCALAR & 29.55 & 28.90 & 30.74 & 1.93 & 1.00$\times$ \\
    IFX-AVX2 & 3.23 & 2.77 & 3.29 & 6.89 & 9.15$\times$ \\
    IFX-AVX512-AUTO & 2.58 & 2.42 & 2.69 & 3.61 & 11.45$\times$ \\
    IFX-AVX512-ZMM & 2.42 & 2.26 & 3.47 & 16.47 & 12.21$\times$ \\
    \bottomrule
    \end{tabular}
    \caption{Native SGEMM execution time and within-compiler speedup.}
    \label{tab:sgemm-timing}
\end{table}

For GFortran, AVX2 reduced the median execution time from 24.87~s to 5.68~s, producing a 4.38$\times$ speedup. The forced-ZMM build recorded a similar median of 5.79~s and a 4.30$\times$ speedup. Full-width AVX-512 therefore did not improve the median execution time over AVX2 in this configuration.

The scalar \texttt{ifx} implementation was slower than GF-SCALAR, with median times of 29.55~s and 24.87~s, respectively. This ordering reversed after vectorization. IFX-AVX2 completed in 3.23~s, while the automatically selected AVX-512 configuration reduced the median to 2.58~s. The forced-ZMM implementation recorded the lowest median at 2.42~s, corresponding to a 12.21$\times$ speedup over IFX-SCALAR.

\subsubsection{Generated SIMD Code and Vector Widths}
Hotspots analysis attributed more than 98\% of sampled CPU time to \texttt{MAIN\_} or \texttt{MAIN\_\_} in every configuration, confirming that the explicit SGEMM implementation dominated execution. Table~\ref{tab:sgemm-generated-code} summarizes the generated arithmetic width, hottest sampled instruction, and organization of each hot loop.

The scalar GFortran implementation generated scalar loads, multiplications, additions, and stores using the low lanes of XMM registers. Its inner loop calculated two output updates per iteration. The AVX2 implementation broadcast two scalar values from $B$, loaded one YMM vector, applied two packed FMA operations, and stored the resulting vector to $C$. The forced-ZMM implementation retained the same general loop structure while widening the packed operations and memory accesses from YMM to ZMM registers.

In both vectorized GFortran configurations, the output store received the largest share of hotspot samples: 65.5\% for GF-AVX2 and 72.2\% for GF-AVX512-ZMM. These percentages identify where samples were attributed within the hot loop; they are not interpreted as exact instruction latencies.

The scalar \texttt{ifx} implementation unrolled the inner loop across four consecutive output elements. Each update used scalar XMM multiplication, addition, and storage. The vectorized \texttt{ifx} implementations applied a substantially larger multi-output transformation, broadcasting several values from $B$ and issuing multiple packed FMA operations across independent output vectors.

IFX-AVX512-AUTO selected 256-bit YMM arithmetic despite targeting the AVX-512 architecture. Whereas the inspected IFX-AVX2 hot loop used the YMM0--YMM15 register namespace, IFX-AVX512-AUTO also used YMM16--YMM22, which are available under the AVX-512 register architecture. IFX-AVX512-ZMM widened the transformation to 512-bit ZMM registers and used a large set of broadcast values, loaded output vectors, and packed FMA updates. Its hotspot samples were distributed across the larger unrolled instruction region, with the largest single-instruction share measuring 6.2\%.

\begin{table}[H]
    \centering
    \small
    \setlength{\tabcolsep}{3.5pt}
    \resizebox{\textwidth}{!}{
    \begin{tabular}{llllrl}
        \toprule
        Configuration & Width & Key instructions & \makecell[l]{Hottest sampled\\instruction} & Share & \makecell[l]{Generated loop\\organization} \\
        \midrule
        GF-SCALAR & \makecell[l]{XMM\\scalar} & \texttt{mulss}, \texttt{addss} & \texttt{addss} & 28.5\% & \makecell[l]{Two scalar products\\per iteration} \\
        GF-AVX2 & YMM & \makecell[l]{\texttt{vbroadcastss},\\\texttt{vfmadd213ps},\\\texttt{vfmadd231ps}} & \texttt{vmovups} store & 65.5\% & \makecell[l]{Two broadcast scalars\\and two packed FMAs} \\
        GF-AVX512-ZMM & ZMM & \makecell[l]{\texttt{vbroadcastss},\\\texttt{vfmadd213ps},\\\texttt{vfmadd231ps}} & \texttt{vmovups} store & 72.2\% & \makecell[l]{Two broadcast scalars\\and two packed FMAs} \\
        IFX-SCALAR & \makecell[l]{XMM\\scalar} & \texttt{mulss}, \texttt{addss} & \texttt{movss} load & 14.7\% & \makecell[l]{Four scalar output updates\\per iteration} \\
        IFX-AVX2 & YMM & \makecell[l]{\texttt{vbroadcastss},\\\texttt{vfmadd231ps},\\\texttt{vfmadd213ps}} & \texttt{vmovups} store & 16.3\% & \makecell[l]{Heavily unrolled multi-output\\update loop} \\
        IFX-AVX512-AUTO & YMM & \makecell[l]{\texttt{vbroadcastss},\\\texttt{vfmadd231ps},\\\texttt{vfmadd213ps}} & \texttt{vmovups} store & 13.0\% & \makecell[l]{Multi-output loop using\\extended YMM register set} \\
        IFX-AVX512-ZMM & ZMM & \makecell[l]{\texttt{vbroadcastss},\\\texttt{vfmadd231ps},\\\texttt{vfmadd213ps}} & \texttt{vfmadd231ps} & 6.2\% & \makecell[l]{Heavily unrolled multi-output\\ZMM loop} \\
        \bottomrule
    \end{tabular}}
    \caption{Generated code structures for the native SGEMM workload.
    Instruction percentages represent VTune hotspot sample attribution
    within the profiled process.}
    \label{tab:sgemm-generated-code}
\end{table}

Thus, the automatic and explicitly widened AVX-512 configurations did not differ only in register width. The generated loops also differed in register allocation and unrolling structure. Their corresponding microarchitectural behavior is examined in the following subsection.

\subsubsection{Microarchitectural Measurements}
Table~\ref{tab:sgemm-microarchitecture} summarizes the principal Microarchitecture Exploration metrics for the native SGEMM workload. Clockticks and retired instructions are reported in billions. The function-level reports attributed the measured activity predominantly to the generated SGEMM code within \texttt{MAIN\_} or \texttt{MAIN\_\_}.

\begin{table}[H]
    \centering
    \small
    \setlength{\tabcolsep}{3.5pt}
    \resizebox{\textwidth}{!}{
    \begin{tabular}{lrrrrrrr}
    \toprule
    Configuration & Instructions (B) & Clockticks (B) & CPI & Retiring (\%) & \makecell[l]{Core\\Bound (\%)} & \makecell[l]{Memory\\Bound (\%)} & \makecell[l]{Vector\\Capacity (\%)} \\
    \midrule
    GF-SCALAR & 68.023 & 64.090 & 0.942 & 22.4 & 2.5 & 1.3 & 6.2 \\
    GF-AVX2 & 14.585 & 14.316 & 0.982 & 20.6 & 30.5 & 15.7 & 50.0 \\
    GF-AVX512-ZMM & 14.633 & 17.753 & 1.213 & 24.4 & 34.4 & 38.3 & 100.0 \\
    IFX-SCALAR & 77.035 & 75.816 & 0.984 & 20.4 & 18.0 & 9.0 & 6.2 \\
    IFX-AVX2 & 8.018 & 7.399 & 0.923 & 21.1 & 17.8 & 15.9 & 50.0 \\
    IFX-AVX512-AUTO & 6.550 & 6.127 & 0.936 & 21.4 & 14.0 & 11.7 & 50.0 \\
    IFX-AVX512-ZMM & 8.297 & 7.274 & 0.877 & 40.5 & 27.7 & 15.2 & 100.0 \\
    \bottomrule
    \end{tabular}}
    \caption{Microarchitectural measurements for the native SGEMM
    workload.}
    \label{tab:sgemm-microarchitecture}
\end{table}

Both GFortran vectorized configurations retired substantially fewer instructions than GF-SCALAR. GF-AVX2 reduced the instruction count from 68.023 billion to 14.585 billion and the clocktick count from 64.090 billion to 14.316 billion. GF-AVX512-ZMM retired a similar number of instructions but accumulated 17.753 billion clockticks and recorded a higher CPI of 1.213. It reached 100\% Vector Capacity Usage, compared with 50\% for GF-AVX2, but also recorded higher Core Bound and Memory Bound values.

The vectorized \texttt{ifx} configurations retired fewer instructions and accumulated fewer clockticks than IFX-SCALAR. IFX-AVX512-AUTO recorded the lowest counts, with 6.550 billion retired instructions and 6.127 billion clockticks. IFX-AVX512-ZMM recorded a lower CPI of 0.877 and increased Retiring to 40.5\%, but retired 8.297 billion instructions and accumulated 7.274 billion clockticks. Its Vector Capacity Usage increased from 50\% under the automatic YMM-width configuration to 100\% under the forced-ZMM configuration.

Across the vectorized configurations, higher Vector Capacity Usage did not consistently correspond to fewer clockticks. To relate the generated code structures reported in Table~\ref{tab:sgemm-generated-code} to their dynamic execution behavior, Table~\ref{tab:sgemm-instruction-regions} reports measurements aggregated over the selected dominant loop region of each configuration.

The GFortran vectorized loops substantially reduced both retired instructions and clockticks relative to the scalar loop. GF-AVX2 recorded 13.915 billion clockticks and 14.407 billion retired instructions in its dominant region. Widening the same compact structure to ZMM registers did not reduce the region instruction count, which remained 14.474 billion, and increased clockticks to 17.194 billion and region CPI to 1.188.

The vectorized \texttt{ifx} regions recorded fewer clockticks and retired instructions than the corresponding GFortran regions. IFX-AVX512-AUTO produced the lowest region counts, at 5.215 billion clockticks and 5.710 billion instructions. IFX-AVX512-ZMM recorded a lower region CPI of 0.842, but its much larger unrolled block retired 8.225 billion instructions and accumulated 6.926 billion clockticks. Thus, the lower region CPI of the forced-ZMM loop did not compensate fully for its larger generated instruction stream.

\begin{table}[H]
    \centering
    \small
    \setlength{\tabcolsep}{3.5pt}
    \resizebox{\textwidth}{!}{
    \begin{tabular}{llrrrl}
    \toprule
    Configuration & \makecell[l]{Selected dominant\\region} & \makecell[l]{Clockticks\\(B)} & \makecell[l]{Instructions\\(B)} & \makecell[l]{Region\\CPI} & Principal observation \\
    \midrule
    GF-SCALAR & Scalar update loop & 63.089 & 67.315 & 0.937 & Two scalar output updates \\
    GF-AVX2 & \makecell[l]{Compact YMM\\FMA loop} & 13.915 & 14.407 & 0.966 & \makecell[l]{Two packed FMAs and\\one vector store} \\
    GF-AVX512-ZMM & \makecell[l]{Compact ZMM\\FMA loop} & 17.194 & 14.474 & 1.188 & \makecell[l]{Wider operations with\\higher region CPI} \\
    IFX-SCALAR & \makecell[l]{Four-way scalar\\update loop} & 74.479 & 76.596 & 0.972 & \makecell[l]{Four unrolled scalar\\output updates} \\
    IFX-AVX2 & \makecell[l]{Multi-output YMM\\FMA loop} & 6.245 & 6.905 & 0.904 & \makecell[l]{Heavily unrolled\\packed updates} \\
    IFX-AVX512-AUTO & \makecell[l]{Multi-output YMM\\FMA loop} & 5.215 & 5.710 & 0.913 & \makecell[l]{Expanded AVX-512\\register namespace} \\
    IFX-AVX512-ZMM & \makecell[l]{Multi-output ZMM\\FMA loop} & 6.926 & 8.225 & 0.842 & \makecell[l]{Large full-width\\unrolled region} \\
    \bottomrule
    \end{tabular}}
    \caption{Instruction-level measurements for selected dominant native SGEMM loop regions. Clockticks and retired instructions were summed across every instruction in each bounded loop block.}
    \label{tab:sgemm-instruction-regions}
\end{table}

\subsubsection{Memory-Hierarchy Behavior}
Table~\ref{tab:sgemm-memory-hierarchy} reports the memory-hierarchy components measured for the native SGEMM configurations. The table also includes Data Translation Lookaside Buffer (DTLB) overhead because the forced-ZMM \texttt{ifx} configuration recorded a materially higher value than the other configurations.

\begin{table}[H] 
    \centering 
    \small 
    \setlength{\tabcolsep}{4pt} \resizebox{\textwidth}{!}{ 
    \begin{tabular}{lrrrrrrr} 
        \toprule Configuration & \makecell[l]{Memory\\Bound (\%)} & \makecell[l]{L1\\Bound (\%)} & \makecell[l]{L2\\Bound (\%)} & \makecell[l]{L3\\Bound (\%)} & \makecell[l]{DRAM\\Bound (\%)} & \makecell[l]{Store\\Bound (\%)} & \makecell[l]{DTLB\\Overhead (\%)} \\ 
        \midrule 
        GF-SCALAR & 1.3 & 2.2 & 1.7 & 0.4 & 0.6 & 0.1 & 0.5 \\ 
        GF-AVX2 & 15.7 & 0.0 & 3.3 & 9.6 & 3.0 & 0.4 & 0.0 \\ 
        GF-AVX512-ZMM & 38.3 & 1.6 & 10.7 & 25.8 & 7.4 & 0.3 & 0.5 \\ 
        \midrule IFX-SCALAR & 9.0 & 1.0 & 0.9 & 0.4 & 0.8 & 0.1 & 0.8 \\ 
        IFX-AVX2 & 15.9 & 3.2 & 2.3 & 0.9 & 4.6 & 0.7 & 2.1 \\ 
        IFX-AVX512-AUTO & 11.7 & 0.9 & 2.3 & 0.9 & 4.6 & 0.9 & 0.0 \\ 
        IFX-AVX512-ZMM & 15.2 & 5.4 & 11.3 & 2.2 & 6.5 & 1.2 & 7.8 \\ 
        \bottomrule 
    \end{tabular}} 
    \caption{Memory-hierarchy measurements for the native SGEMM workload. Cache-level metrics are VTune submetrics and are not expected to sum directly to the top-level Memory Bound value.} 
    \label{tab:sgemm-memory-hierarchy} 
\end{table} 

The GFortran configurations exhibited the largest change across vector widths. Memory Bound increased from 1.3\% for GF-SCALAR to 15.7\% for GF-AVX2 and 38.3\% for GF-AVX512-ZMM. The forced-ZMM configuration recorded the highest L3 Bound value at 25.8\%, together with 10.7\% L2 Bound and 7.4\% DRAM Bound. 

The \texttt{ifx} vectorized configurations showed lower top-level Memory Bound values than GF-AVX512-ZMM. IFX-AVX512-AUTO recorded 11.7\% Memory Bound, while IFX-AVX512-ZMM recorded 15.2\%. The forced-ZMM configuration also showed higher L1 Bound, L2 Bound, DRAM Bound, and DTLB overhead than the automatic YMM-width configuration. Store Bound remained low across all configurations, with a maximum value of 1.2\%. 

These results show that the approximately 3~MiB nominal matrix working set did not produce the same cache behavior across generated implementations. The relationship between vector width, generated loop structure, cache pressure, and execution time is examined in Section~\ref{sec-5}.

\subsection{Cross-Kernel Summary}
Table~\ref{tab:cross-kernel-summary} consolidates the representative timing, generated-code, and microarchitectural results used to compare the two workloads and answer the three research questions.

\begin{table}[H]
    \centering
    \small
    \resizebox{\textwidth}{!}{
    \begin{tabular}{lllrrrrr}
    \toprule
    Kernel & Configuration & Generated structure & \makecell[l]{Median\\time (s)} & Speedup & CPI & \makecell[l]{Core\\Bound (\%)} & \makecell[l]{Vector\\Capacity (\%)} \\
    \midrule
    Inner product & GF-SCALAR & Persistent scalar accumulator & 78.52 & 1.00$\times$ & 0.653 & 54.9 & 6.2 \\
    Inner product & GF-AVX512-ZMM & In-loop ZMM horizontal reduction & 78.17 & 1.00$\times$ & 1.208 & 75.2 & 11.8 \\
    Inner product & IFX-SCALAR & Unrolled scalar partial sums & 52.37 & 1.00$\times$ & 0.946 & 58.0 & 6.2 \\
    Inner product & IFX-AVX512-ZMM & Four ZMM accumulators & 3.31 & 15.82$\times$ & 0.995 & 31.9 & 96.3 \\
    \midrule
    Native SGEMM & GF-AVX2 & Compact YMM FMA loop & 5.68 & 4.38$\times$ & 0.982 & 30.5 & 50.0 \\
    Native SGEMM & GF-AVX512-ZMM & Compact ZMM FMA loop & 5.79 & 4.30$\times$ & 1.213 & 34.4 & 100.0 \\
    Native SGEMM & IFX-AVX512-AUTO & Multi-output YMM FMA loop & 2.58 & 11.45$\times$ & 0.936 & 14.0 & 50.0 \\
    Native SGEMM & IFX-AVX512-ZMM & Multi-output ZMM FMA loop & 2.42 & 12.21$\times$ & 0.877 & 27.7 & 100.0 \\
    \bottomrule
    \end{tabular}}
    \caption{Representative cross-kernel timing, code-generation, and microarchitectural results. Configurations were selected to show the principal scalar, AVX2, automatically selected, and forced-ZMM contrasts. Speedup is relative to the scalar configuration produced by the same compiler.}
    \label{tab:cross-kernel-summary}
\end{table}

\paragraph{How do GFortran and Intel ifx transform the same FP32 Fortran kernels under scalar, AVX2, and AVX-512 configurations, including compiler-selected and explicitly requested vector widths?}
GFortran and \texttt{ifx} generated materially different execution structures from the same source kernels. For the inner product, GFortran performed lane extraction and scalar accumulation within each vector-loop iteration, whereas \texttt{ifx} maintained several independent accumulators and delayed the final reduction until loop exit. For SGEMM, both compilers generated packed FMA operations, but \texttt{ifx} produced larger multi-output transformations. IFX-AVX512-AUTO selected YMM arithmetic for both workloads, while the explicit 512-bit preference produced ZMM arithmetic.

\paragraph{How does the mathematical structure of a kernel, particularly reduction dependencies and independent accumulation paths, affect the performance benefit obtained from wider SIMD execution?}
The performance benefit from SIMD depended on both kernel structure and the compiler-generated accumulation strategy. GFortran obtained little benefit from vectorizing the dependency-sensitive inner product, but achieved more than a fourfold speedup for SGEMM. The independent accumulator structures generated by \texttt{ifx} produced substantial speedups for both workloads, reaching 15.82$\times$ for the inner product and 12.21$\times$ for SGEMM relative to the corresponding \texttt{ifx} scalar configurations.

\paragraph{Which microarchitectural characteristics explain cases where wider vectors or higher Vector Capacity Usage do not produce the lowest execution time?}
Wider vectors and higher Vector Capacity Usage did not independently determine execution time. The relevant characteristics were dynamic instruction count, clockticks, CPI, Core Bound, Memory Bound, and cache- and translation-related pressure. GF-AVX512-ZMM reached 100\% Vector Capacity Usage for SGEMM but accumulated more clockticks and recorded higher CPI, Core Bound, and Memory Bound than GF-AVX2. IFX-AVX512-ZMM also retired more SGEMM instructions and accumulated more clockticks than IFX-AVX512-AUTO despite its lower CPI and 100\% Vector Capacity Usage. The forced-ZMM configuration additionally recorded higher L1 Bound, L2 Bound, DRAM Bound, and DTLB overhead. Thus, higher vector utilization did not offset the larger dynamic instruction stream and greater execution-, cache-, and translation-related pressure observed in these configurations.

\section{Discussion}
\label{sec-5}
\subsection{Compiler Transformation Matters More Than Nominal SIMD Width}
The results show that compiler transformation strategy mattered more than nominal SIMD width alone. This was clearest for the inner product, where GFortran widened the multiplication under AVX2 and AVX-512 but performed lane extraction and scalar accumulation within every vector-loop iteration. The generated loops therefore retained one persistent accumulator and added repeated shuffle, extraction, and scalar-add operations. In contrast, \texttt{ifx} reorganized the same reduction around several independent partial sums and delayed the final horizontal reduction until after the main loop. Even IFX-SCALAR used an unrolled partial-sum tree and outperformed both vectorized GFortran configurations. The comparison demonstrates that emitting wider vector instructions is not sufficient when the surrounding reduction structure continues to constrain execution.

\subsection{Reduction Dependencies and Independent Accumulation Paths}
The contrast between the inner product and native SGEMM further demonstrates how mathematical structure affects the benefit obtained from SIMD. The inner product contains one loop-carried reduction dependency, so vector multiplication alone cannot remove the serial accumulation path. GFortran's vectorized inner-product implementations retired fewer instructions than GF-SCALAR, but their in-loop horizontal reductions were accompanied by higher region CPI and Core Bound. AVX2 consequently produced only a 1.05$\times$ speedup, while forced ZMM provided no material improvement. Native SGEMM instead exposes many independent, contiguous output updates for each fixed pair of $j$ and $k$. Both compilers could retain these updates in packed form and use fused multiply-add instructions without performing a horizontal reduction inside the main loop. GFortran therefore achieved speedups greater than 4$\times$ for SGEMM, while the larger multi-output transformations generated by \texttt{ifx} produced speedups between 9.15$\times$ and 12.21$\times$. These results indicate that wider SIMD execution becomes more effective when the kernel and compiler-generated loop expose independent accumulation paths.

\subsection{Why Higher Vector Capacity Did Not Always Produce Lower Runtime}
\label{sub:5-3}
Vector Capacity Usage was likewise insufficient as a standalone performance indicator. For GFortran SGEMM, GF-AVX512-ZMM reached 100\% Vector Capacity Usage, compared with 50\% for GF-AVX2, but recorded a slightly higher median execution time. The two configurations retired similar numbers of instructions, while the forced-ZMM build accumulated more clockticks and recorded higher CPI, Core Bound, and Memory Bound. Its dominant loop also increased region CPI from 0.966 to 1.188 without reducing the retired instruction count. The memory-hierarchy measurements showed corresponding increases in L2 Bound, L3 Bound, and DRAM Bound. Full utilization of 512-bit arithmetic therefore did not compensate for the greater execution- and memory-related pressure observed in the generated implementation. This does not imply that ZMM execution inherently causes cache stalls; the measured behavior belongs to the complete generated loop, including its instruction scheduling, memory accesses, and register use.

\subsection{Compiler-Selected Versus Forced Vector Width}
The comparison between compiler-selected and explicitly requested width reinforces the point established in Section~\ref{sub:5-3}. IFX-AVX512-AUTO selected 256-bit YMM arithmetic for both workloads despite targeting the AVX-512 architecture. For SGEMM, it used the expanded AVX-512 register namespace and produced the smallest dynamic instruction stream and the fewest VTune clockticks. The forced-ZMM build achieved a lower CPI and 100\% Vector Capacity Usage, but generated a much larger unrolled loop, retired more instructions, and accumulated more clockticks. It also recorded higher L1 Bound, L2 Bound, DRAM Bound, and DTLB overhead. Nevertheless, IFX-AVX512-ZMM produced the lowest standalone median time for both workloads, although its SGEMM timing variability was higher. The automatic and forced configurations therefore cannot be interpreted as a controlled comparison of width alone because unrolling, register allocation, dynamic instruction count, and memory behavior changed simultaneously. Overall, the results show that vector width must be evaluated as one component of the complete compiler-generated implementation rather than as an independent measure of expected performance.

\section{Threats to Validity}
This study evaluates two fixed-size FP32 kernels on one Intel Tiger Lake processor under WSL2, so the results should not be generalized directly to other processors, operating systems, compilers, data sizes, or precisions. Standalone timings used seven runs per configuration, whereas each VTune configuration was represented by one systematic profile; small differences in individual profiler submetrics may therefore reflect measurement variability. In addition, the native SGEMM kernel intentionally excluded cache blocking, matrix packing, OpenMP, and external BLAS libraries, so its results characterize compiler transformation of the explicit Fortran loop rather than optimized production SGEMM. Finally, compiler configurations could alter vector width, unrolling, register allocation, and instruction scheduling simultaneously; observed differences therefore cannot be attributed to SIMD width alone.

\section{Future Work}
Future work should evaluate whether the observed behavior generalizes across additional processor architectures, native Linux environments, problem sizes, compiler versions, and Fortran compilers. Repeated VTune collections would also help quantify the variability of the reported microarchitectural metrics. Controlled source variants could isolate vector width, unrolling, and accumulator count instead of allowing these properties to change simultaneously through compiler options. For native SGEMM, introducing cache blocking as a separate experiment could further examine how explicit data-reuse transformations affect the relative performance of YMM- and ZMM-width execution.

\section{Conclusion}
This study compared GFortran and Intel \texttt{ifx} code generation for two single-threaded FP32 Fortran kernels on an Intel Tiger Lake processor under scalar, AVX2, compiler-selected AVX-512, and explicitly requested 512-bit configurations. The results show that nominal SIMD width alone did not determine performance. GFortran and \texttt{ifx} transformed the same source kernels into materially different reduction, unrolling, and register-allocation structures. In particular, IFX-AVX512-AUTO selected YMM arithmetic for both workloads, whereas the explicit 512-bit preference produced ZMM arithmetic.

The performance benefit from SIMD depended on both the mathematical structure of the kernel and the compiler-generated accumulation strategy. For the dependency-sensitive inner product, GFortran performed horizontal reduction within every vector-loop iteration and obtained little benefit from wider SIMD. The independent partial-sum structures generated by \texttt{ifx} reduced the dynamic instruction stream and produced a maximum speedup of 15.82$\times$. Native SGEMM exposed independent packed output updates and benefited more consistently from fused multiply-add execution: GFortran achieved speedups above 4$\times$, while \texttt{ifx} reached 12.21$\times$ relative to its scalar configuration.

Higher Vector Capacity Usage did not necessarily produce the lowest execution time. Forced-ZMM configurations could increase dynamic instruction count, CPI, execution-resource pressure, or memory-hierarchy and translation-related pressure, depending on the generated loop. The results therefore demonstrate that SIMD performance must be evaluated through the complete compiler-generated implementation, including accumulation structure, unrolling, register allocation, clockticks, retired instructions, and data delivery, rather than through vector width or Vector Capacity Usage in isolation.

\printbibliography

\end{document}